\documentclass[sigconf]{acmart}

\usepackage{booktabs}
\usepackage{xurl}
\newcommand{\code}[1]{\path{#1}}
\usepackage{makecell}

\usepackage{pgfplots}
\pgfplotsset{compat=1.18}

\usepackage{pgfplotstable}

\usepgfplotslibrary{colormaps}

\usepackage{tikz}
\usetikzlibrary{arrows.meta, positioning, shapes.geometric}

\definecolor{TechBlue}{HTML}{A9D6F5}
\definecolor{LegalGold}{HTML}{F3D48B}
\definecolor{GriefRose}{HTML}{E8A0A8}
\definecolor{AdviceGreen}{HTML}{A8D5BA}

\AtBeginDocument{%
  }

\copyrightyear{2026}
\acmYear{2026}
\setcopyright{cc}
\setcctype{by}
\acmConference[NSPW '26]{New Security Paradigms Workshop}{September 27--30, 2026}{Sooke, BC, Canada}
\acmBooktitle{New Security Paradigms Workshop (NSPW '26), September 27--30, 2026, Sooke, BC, Canada}
\acmDOI{10.1145/3872859.3872864}
\acmISBN{979-8-4007-2658-3/2026/09}

\begin{document}

\title{The User Is Gone, the System Remains: Post-User Security and Digital Governance After Death}

\author{Supriya Khadka}
\orcid{0009-0008-4126-624X}
\affiliation{%
  \institution{George Mason University}
  \city{Fairfax, Virginia}
  \country{USA}}
\email{skhadk@gmu.edu}

\author{Dhiman Goswami}
\orcid{0000-0002-0112-9653}
\affiliation{%
  \institution{George Mason University}
  \city{Fairfax, Virginia}
  \country{USA}}
\email{dgoswam@gmu.edu}

\author{Sanchari Das}
\orcid{0000-0003-1299-7867}
\affiliation{%
  \institution{George Mason University}
  \city{Fairfax, Virginia}
  \country{USA}}
\email{sdas35@gmu.edu}

\renewcommand{\shortauthors}{Khadka et al.}

\begin{abstract}
Digital systems continue to govern accounts, devices, data, and recovery channels after the account holder dies, even though security and privacy mechanisms are usually designed around a user who can authenticate, consent, recover access, object, or clarify intent. We introduce \textit{post-user security} to describe the security and privacy problems that emerge when digital systems continue operating after the user can no longer act. To examine these problems in practice, we conducted an empirical content analysis of $800$ Reddit posts about post-mortem digital privacy and security. We coded posts across eight dimensions: digital asset, actor requesting access, desired action, privacy tension, access barrier, policy gap, emotional context, and risk type, and analyzed relationships using descriptive statistics and bias-corrected Cramer's $V$. Our findings show that post-mortem digital privacy extends beyond social media memorialization and digital inheritance: phones and devices were the most common digital asset category (29.9\%), socially connected actors made most claims (70.6\%), and data loss was the dominant risk (49.1\%). Reported governance gaps also spanned multiple institutional layers, including device access, absent legacy planning, unclear platform processes, fraud response, and legal uncertainty. Based on these findings, we derive a Post-Mortem Digital Governance Framework and apply it to policy design, showing how post-mortem governance can move toward purpose-limited, asset-specific, actor-sensitive, and context-aware mechanisms.

\end{abstract}



\maketitle

\section{Introduction}
Digital systems rarely end with the user. A person dies, but their accounts, devices, data, and the rules built around them continue to operate. Their phone may remain locked, even if it contains the only copy of family photos, messages, or account recovery codes. Their social media profile may keep appearing in notifications, become a memorial space, or attract unwanted access. Their email, cloud storage, financial accounts, subscriptions, and password managers may still be governed by platform rules, billing cycles, fraud controls, and recovery procedures. For surviving family members, partners, friends, executors, and other affected actors, death can turn ordinary security mechanisms into urgent problems of privacy, memory, fraud, evidence, and estate management.

These cases expose a boundary condition for account-centric security. Security and privacy systems typically assume a living account holder who can authenticate, recover access, consent to disclosure, object to misuse, and clarify intent~\cite{doyle2023digital,acquisti2015privacy,das2018johnny}. After death, the account and its governing mechanisms persist, but the user can no longer participate in these decisions. We call the resulting security and privacy problems \textit{post-user security}. We propose shifting from user-anchored security to account-lifecycle governance, where authority after the user's death depends on the purpose of the action, the asset involved, and the claimant's relationship, instead of a binary decision to grant or deny account access.

Prior work has examined post-mortem privacy, digital remains, digital inheritance, memorialization, platform stewardship, and posthumous dignity~\cite{harbinja2017post, wolf2022ethical, cunneen2025bones, petkovic2007digital, rashid2025digital, khadka2026acts}. These works establish that digital data can remain socially, emotionally, legally, and economically significant after death. However, less attention has been paid to the operational failures that appear when security systems designed for living users continue to govern devices, accounts, archives, credentials, and recovery channels after the user is gone. The issue is not only what should happen to data after death, but how systems should evaluate access, preservation, deletion, fraud prevention, evidence, and account management when the original user can no longer participate.

To examine these problems, we analyzed $800$ Reddit posts from technical support, legal advice, estate planning, grief support, and other communities. The posts describe challenges with account access, data preservation, platform policies, fraud, and post-mortem authority. We coded posts across eight dimensions: digital asset, claiming actor, desired action, privacy tension, barrier, policy gap, emotional context, and risk type. These dimensions illustrate how individual requests raise broader questions of authority, risk, and governance. Four questions guide our research:

\begin{itemize}
    \item \textbf{RQ1}: What digital assets become security and privacy problems after the account holder dies?
    \item \textbf{RQ2}: Who attempts to act after the user's death, and what social, legal, emotional, or practical claims do they make?
    \item \textbf{RQ3}: What conflicts emerge when security mechanisms designed for living users continue operating after death?
    \item \textbf{RQ4}: What governance gaps do these cases reveal for post-mortem security, privacy, and platform policy?
\end{itemize}

Our analysis shows that phones and devices were the most common digital asset category, often acting as gateways to photos, messages, recovery channels, financial accounts, and evidence. The actors attempting to act were usually socially connected people, especially children, extended family members, siblings, friends, and partners, rather than formal legal representatives. Data loss was the dominant risk, showing that post-mortem privacy harm includes failed access and failed preservation alongside exposure and misuse. The association matrix further shows that these cases were strongly shaped by emotional context, desired action, privacy tension, barriers, and policy gaps. Governance failures were fragmented across device access, absent legacy planning, unclear platform processes, fraud response, and legal uncertainty.

Based on these findings, we develop a Post-Mortem Digital Governance Framework organized around six core dimensions: digital remains, claiming actors, post-mortem actions, governance tensions, access barriers, and policy gaps. The framework also treats emotional context and risk type as cross-cutting layers, reflecting their role in shaping how post-mortem requests are interpreted. We then apply the framework to platform and policy design, arguing for post-mortem governance mechanisms that are purpose-limited, asset-specific, actor-sensitive, and context-aware. We also apply the framework to two German court cases concerning inherited social media accounts, selected because they are among the few publicly documented instances in which an institution, rather than a survivor, had to resolve the same access-versus-control tension that recurs throughout our corpus, offering an illustrative application of the framework to independently documented cases beyond user-generated discourse. This paper makes four contributions:

\begin{itemize}
    \item We introduce \textit{post-user security} as a framing for security and privacy failures that emerge at the end of user participation, when digital systems continue operating after the account holder can no longer authenticate, consent, recover access, object, or clarify intent.
    
    \item We conduct an empirical content analysis of $800$ Reddit posts to identify the digital assets, actors, desired actions, privacy tensions, barriers, risks, and policy gaps that structure post-mortem digital privacy problems.
    
    \item We derive a Post-Mortem Digital Governance Framework that organizes user-generated cases across six dimensions: digital remains, claiming actors, post-mortem actions, governance tensions, access barriers, and policy gaps.
    
    \item We apply the framework to platform and policy design, showing why post-user security requires purpose-limited, asset-specific, actor-sensitive, and context-aware governance rather than ordinary account-centric access control.
\end{itemize}

Post-mortem digital governance is not a problem any single framework can resolve. Norms surrounding death, inheritance, mourning, and the dignity of the dead vary across countries, cultures, and religions~\cite{toplean2026digital,pearce2024christian,yang2025digital}. Legal protections for the deceased's data also vary, ranging from no protection to rights exercisable by heirs~\cite{patti2019digital,edwards2013protecting}. Our framework does not attempt to resolve these differences. Instead, it identifies the considerations involved in governance decisions and gaps in existing mechanisms, while leaving outcomes to the applicable legal and cultural context.

\section{Post-User Security}

\subsection{Existing Accounts of Post-Mortem Privacy}
Security systems are built around users who are expected to remain available, an assumption that no longer holds after death. Prior work has examined the consequences of this failure through questions of inheritance~\cite{tkach2024model, patti2019digital}, memorialization~\cite{acker2014death, ulguim2018digital}, archival preservation~\cite{ponterotto2015pursuit, acker2014death}, medical data donation~\cite{hendricks2024survey, pearce2024christian}, platform governance~\cite{peros2025navigating, park2020ontology}, and posthumous dignity~\cite{bak2022contextual, yang2025digital}. Technical approaches have also explored digital wills and access controls for managing digital assets after death~\cite{chen2025beyondlife}. 
Book-length treatments have examined the cultural, commercial, and legal afterlife of personal data~\cite{kasket2019all,ohman2024afterlife,harbinja2022digital} and survey work has begun to document what users themselves want done with their data after death~\cite{reeves2024data,harbinja2026digital}.

Across these domains, the central concern is that digital data does not disappear with the person. Social media profiles become memorial spaces~\cite{ulguim2018digital, wang2025ephemeral}, emails and cloud archives become personal records~\cite{orita2022inheritance, akramov2024impact}, medical data may matter to relatives or researchers~\cite{maixner2001confidentiality, iwasaki2025digital}, and platform accounts remain governed by terms of service~\cite{acker2014death, pierer2019inheritability, adhikari2023evolution, das2018modularity}. Legal scholarship examines whether heirs can inherit digital assets~\cite{akramov2024impact, farooqui2022inheritance}, platform terms can restrict succession~\cite{park2020ontology, viana2017analysis}, and the deceased retain privacy or data-protection standing~\cite{harbinja2023governing, tasse2011return, pierer2019inheritability}. HCI and archival work examines how digital remains persist as memory objects, personal archives, and networked traces~\cite{snow2025personal, allegrezza2022recent}. Earlier work introduced mortality as a design consideration and explored how interactive systems support bereaved people~\cite{massimi2009dying,massimi2011dealing}. Recent research examines privacy and consent concerns surrounding posthumous AI-generated representations, including voice cloning~\cite{vander2026maybe}. Medical and bioethics scholarship considers whether posthumous data should be protected, disclosed to relatives, or used for public benefit~\cite{sood2025challenges,shaw2015data}.

These accounts reveal several recurring tensions. One tension concerns \textit{heir access versus deceased privacy}: heirs may need access to administer an estate, preserve memories, or understand the circumstances of death, while the deceased may have had privacy interests in messages, accounts, and intimate records~\cite{pierer2019inheritability, snow2025personal, tasse2011return, harbinja2023governing}. Another concerns \textit{legal authority versus platform terms}: inheritance law may recognize successors or fiduciaries, while platforms may restrict access, freeze accounts, memorialize profiles, or rely on account-level terms of service~\cite{nekit2020legal, mirshekari2020digital, slaughter2015barriers}. A third concerns \textit{individual autonomy versus public or family benefit}, especially in medical and genetic data contexts where posthumous data may matter to living relatives or society~\cite{siminoff2017confidentiality, maixner2001confidentiality, klioueva2018design, shade2019ethical,saka2026sok}.

These works provide important perspectives on the social, legal, and technical challenges of managing digital data after death, including inheritance, consent, memorialization, and mechanisms for protecting or transferring digital assets. Building on this research, our paper examines the operational difficulties that arise when security and privacy systems designed for living users continue operating after they can no longer act.

\begin{table*}[t]
  \caption{Search Strategy and Subreddit Corpus}
  \label{tab:corpus_details}
  \centering
  \small
  \begin{tabular}{>{\raggedright\arraybackslash}p{0.22\linewidth} p{0.7\linewidth}}
    \toprule
    \textbf{Category} & \textbf{Details} \\
    \midrule
    \textbf{Targeted Subreddits} & \texttt{r/privacy}, \texttt{r/personalfinance}, \texttt{r/AskReddit}, \texttt{r/NoStupidQuestions}, \texttt{r/legaladvice}, \texttt{r/relationships}, \texttt{r/GriefSupport}, \texttt{r/EstatePlanning}, \texttt{r/DataHoarder}, \texttt{r/techsupport} \\
    \addlinespace
    \textbf{Primary Keyword Queries} & \texttt{"digital legacy"}, \texttt{"digital estate"}, \texttt{"dead man switch"}, \texttt{"digital executor"}, \texttt{"memorialized account"}, \texttt{"legacy contact"}, \texttt{"after I die" account}, \texttt{"after I die" password}, \texttt{"when I die" account}, \texttt{"when I die" password}, \texttt{"passed away" account}, \texttt{"passed away" password}, \texttt{"deceased" account}, \texttt{"deceased" password}, \texttt{"dead person" phone}, \texttt{"dead person" account}, \texttt{"delete account" deceased}, \texttt{"facebook memorialized"}, \texttt{"apple legacy contact"}, \texttt{"google inactive account manager"} \\
    \addlinespace
    \textbf{Secondary Filter (Mortality)} & \texttt{die}, \texttt{death}, \texttt{dead}, \texttt{deceased}, \texttt{passed away}, \texttt{pass away}, \texttt{when i die}, \texttt{after i die} \\
    \addlinespace
    \textbf{Secondary Filter (Digital)} & \texttt{account}, \texttt{password}, \texttt{phone}, \texttt{email}, \texttt{facebook}, \texttt{google}, \texttt{apple}, \texttt{data}, \texttt{privacy}, \texttt{access}, \texttt{delete}, \texttt{memorialized}, \texttt{legacy}, \texttt{estate}, \texttt{executor}, \texttt{inactive account} \\
    \bottomrule
  \end{tabular}
\end{table*}

\subsection{The End of User Participation in Security}

Security and privacy systems are usually organized around an active user. The account holder is expected to authenticate, recover access, configure settings, consent to disclosure, object to misuse, respond to fraud, and clarify intent when ambiguity arises~\cite{acquisti2015privacy}. These assumptions are built into passwords, device locks, account recovery systems, two-factor authentication, platform policies, fraud detection mechanisms, and data-retention practices~\cite{markert2023transcontinental}.

Death removes this active participant while leaving the surrounding digital system intact. Accounts remain online, devices stay locked, cloud archives persist, subscriptions continue, recommendation systems operate, and platforms continue enforcing policies~\cite{doyle2023digital, locasto2011security}. The system still recognizes an account, but the person around whom the account was organized can no longer perform the actions that the security model assumes~\cite{morse2022posthumous}.

We use \textit{post-user security} to describe security and privacy failures that emerge when digital systems continue operating after the account holder can no longer authenticate, consent, recover access, object, or clarify intent. The term \textit{post-user} is deliberate. The problem is not merely that the person is deceased; it is that the system continues to treat the account as if the user remains available. The account persists, the data persists, and the risks persist, but the user’s capacity to participate in governance has ended.

This framing also distinguishes post-user security from a narrow account-access problem. A password can protect the deceased's privacy while preventing survivors from retrieving family photos~\cite{holt2021personal, morse2022posthumous}. A recovery phone number can secure an account while blocking access when the device is unavailable~\cite{acker2014death, buitelaar2017post,walsh2021my}. Platform policies can prevent unauthorized disclosure while leaving relatives unable to close, memorialize, export, or preserve an account~\cite{yin2026if, nakagawa2024using, bahri2015happens, brubaker2016legacy}. A financial or subscription account can create obligations after the account holder can no longer manage it~\cite{holt2021personal, pierer2019inheritability}. These cases expose a mismatch between systems built around user control and situations where user control is no longer possible.

This makes post-user security a concrete instance of ``the end of security'' as a design assumption rather than the end of security as a practice. Authentication, consent, recovery, and appeal continue to matter, but responsibility for these functions shifts to survivors, platforms, legal representatives, or institutions. What ends is the active user's role as the organizing center of security, while the systems and their governance obligations remain.

\subsection{Operationalizing Post-User Security}
Post-user security requires moving from abstract rights debates to the concrete situations in which post-mortem digital problems arise. In practice, survivor requests are rarely about unrestricted control over an entire account. They are often tied to specific actions: recovering photos, exporting files, closing accounts, preventing fraud, managing bills, preserving evidence, memorializing profiles, or planning future disclosure~\cite{kutler2011protecting, andreea2026post, allen2024postmortem, thangaraj2025s}. Each action involves a different combination of asset type, actor legitimacy, privacy risk, emotional context, and institutional process.

This operational view shows why post-mortem privacy cannot be reduced to a single access decision. A child closing a deceased parent's subscription, a sibling recovering photos from a locked phone, or a partner preserving messages after suspicious circumstances each faces different governance questions. These depend on the requested action, the actor involved, the digital remain, the potential harm, and the available pathway for resolution.

We therefore treat post-user security as a sociotechnical governance problem~\cite{doyle2023digital,holt2021personal,das2020humans}. Post-mortem cases involve technical mechanisms such as passwords, device locks, account recovery systems, two-factor authentication, platform interfaces, data retention, and fraud controls~\cite{holt2021personal,prates2015making}; social contexts such as grief, family responsibility, emotional attachment, practical account management, and contested authority~\cite{doyle2023digital,morse2022posthumous}; and institutional structures such as platform policies, legal documentation, fiduciary roles, terms of service, and cross-jurisdictional uncertainty~\cite{buitelaar2017post,harbinja2022digital}. Our analysis examines how these components converge around specific post-mortem cases: the digital remain involved, the actor making a claim, the action requested, the tension created, the barrier encountered, the risk described, and the governance gap exposed.

The following empirical study applies this framing through a content analysis of Reddit posts. By examining how these components appear in user-reported cases, we establish an empirical basis for the proposed post-mortem digital governance framework.

\section{Methodology}
We conducted an empirical content analysis of Reddit posts to examine how post-mortem digital privacy and security problems are described in user-generated discourse. We focus on posts where death, dying, bereavement, or after-death planning intersects with digital assets, account access, data preservation, platform governance, fraud, or privacy. Our goal is not to estimate the population-level prevalence of post-mortem privacy problems, but to identify recurring patterns of assets, actors, actions, barriers, tensions, risks, and governance gaps that emerge when digital systems continue operating after the account holder can no longer act.

We selected Reddit as our data source for three reasons. First, Reddit hosts long-form, pseudonymous posts in which users describe post-mortem digital problems in detail, including the asset involved, who is affected, and what outcome they are seeking, which shorter-form platforms such as Twitter/X rarely support. Second, Reddit's subreddit structure let us sample the same underlying problem as it surfaces across distinct communities, including technical support, legal advice, financial planning, and grief support, rather than relying on a single self-selected forum. Third, Reddit posts were accessible through public, structured queries at the time of collection, which supported a systematic, reproducible search strategy of the kind described below. We considered alternative sources, including legal advice forums, platform-specific support communities, and Quora, but these either concentrated on a narrower slice of the problem (e.g., legal procedure alone) or lacked the cross-community breadth that let us observe the same underlying problem from multiple angles. As the corpus consists of publicly shared Reddit discussions, it does not capture cases that were never posted or whose outcomes were not reported. We discuss the implications of these limitations in Section~\ref{sec:limitations}.

\subsection{Corpus Construction}
\label{ssec:corpus}
We constructed the corpus through a multi-stage Reddit search and screening process. We began with exploratory searches to identify communities where post-mortem digital privacy issues were likely to appear. We selected ten subreddits covering technology support, finance, legal advice, estate planning, grief, relationships, privacy, and general discussions, since these problems extend beyond privacy-focused communities. Our search terms combined references to death and bereavement with digital assets, account access, credentials, and legacy mechanisms. This helped identify practical problems even when users did not explicitly frame them as post-mortem privacy issues. The subreddit selection was purposive, and the search was intended to capture different types of problems rather than represent Reddit as a whole. The complete query terms and selected communities are provided in Table~\ref{tab:corpus_details}.

\begin{figure*}[t]
\centering
\Description{Stacked bar chart showing the temporal distribution of the final 800-post corpus by subreddit group from 2009 to 2026. Four categories are stacked per year: Tech/Data, Legal/Estate/Finance, Grief/Relationships, and General Advice. Post counts are low in the early years and generally increase over time, particularly after 2020 across all four categories. Tech/Data and Legal/Estate/Finance are consistently the largest contributors from 2018 onward, while Grief/Relationships grows notably from 2021 to 2025. The 2026 bar is shorter than surrounding years and labeled "partial" to indicate it covers only part of the year.}

\definecolor{ViridisPurple}{HTML}{440154}
\definecolor{ViridisBlue}{HTML}{31688E}
\definecolor{ViridisGreen}{HTML}{35B779}
\definecolor{ViridisYellow}{HTML}{FDE725}

\begin{tikzpicture}
\begin{axis}[
    width=\textwidth,
    height=6.9cm,
    ybar stacked,
    bar width=14pt,
    ymin=0,
    ymax=115,
    ylabel={Number of posts},
    xlabel={Year},
    symbolic x coords={2009,2010,2011,2012,2013,2014,2015,2016,2017,2018,2019,2020,2021,2022,2023,2024,2025,2026},
    xtick=data,
    x tick label style={rotate=45, anchor=east, font=\small},
    ymajorgrids=true,
    grid style={dotted, gray!45},
    enlarge x limits=0.02,
    legend style={
        at={(0.5,1.10)},
        anchor=south,
        legend columns=4,
        draw=none,
        font=\small
    },
    axis line style={black!70},
    tick style={black!70}
]

\addplot[
    fill=TechBlue,
    draw=black!55
] coordinates {
    (2009,0) (2010,0) (2011,0) (2012,6) (2013,12) (2014,9)
    (2015,17) (2016,7) (2017,14) (2018,13) (2019,20) (2020,26)
    (2021,34) (2022,28) (2023,35) (2024,32) (2025,39) (2026,14)
};
\addlegendentry{Tech/Data}

\addplot[
    fill=LegalGold,
    draw=black!55
] coordinates {
    (2009,0) (2010,0) (2011,0) (2012,0) (2013,2) (2014,4)
    (2015,7) (2016,2) (2017,11) (2018,15) (2019,10) (2020,17)
    (2021,23) (2022,15) (2023,29) (2024,42) (2025,28) (2026,20)
};
\addlegendentry{Legal/Estate/Finance}

\addplot[
    fill=GriefRose,
    draw=black!55
] coordinates {
    (2009,0) (2010,0) (2011,0) (2012,0) (2013,1) (2014,1)
    (2015,2) (2016,3) (2017,1) (2018,1) (2019,1) (2020,2)
    (2021,8) (2022,4) (2023,13) (2024,11) (2025,24) (2026,9)
};
\addlegendentry{Grief/Relationships}

\addplot[
    fill=AdviceGreen,
    draw=black!55
] coordinates {
    (2009,2) (2010,3) (2011,15) (2012,17) (2013,9) (2014,18)
    (2015,4) (2016,4) (2017,9) (2018,10) (2019,12) (2020,8)
    (2021,20) (2022,15) (2023,10) (2024,11) (2025,15) (2026,6)
};
\addlegendentry{General Advice}

\node[anchor=west, font=\scriptsize, text=black!70] at (axis cs:2026,53) {partial};

\end{axis}
\end{tikzpicture}

\caption{Temporal distribution of the final 800-post corpus by subreddit group. Posts increased substantially after 2020. The 2026 count reflects a partial year.}
\label{fig:year-subreddit-stacked}
\end{figure*}
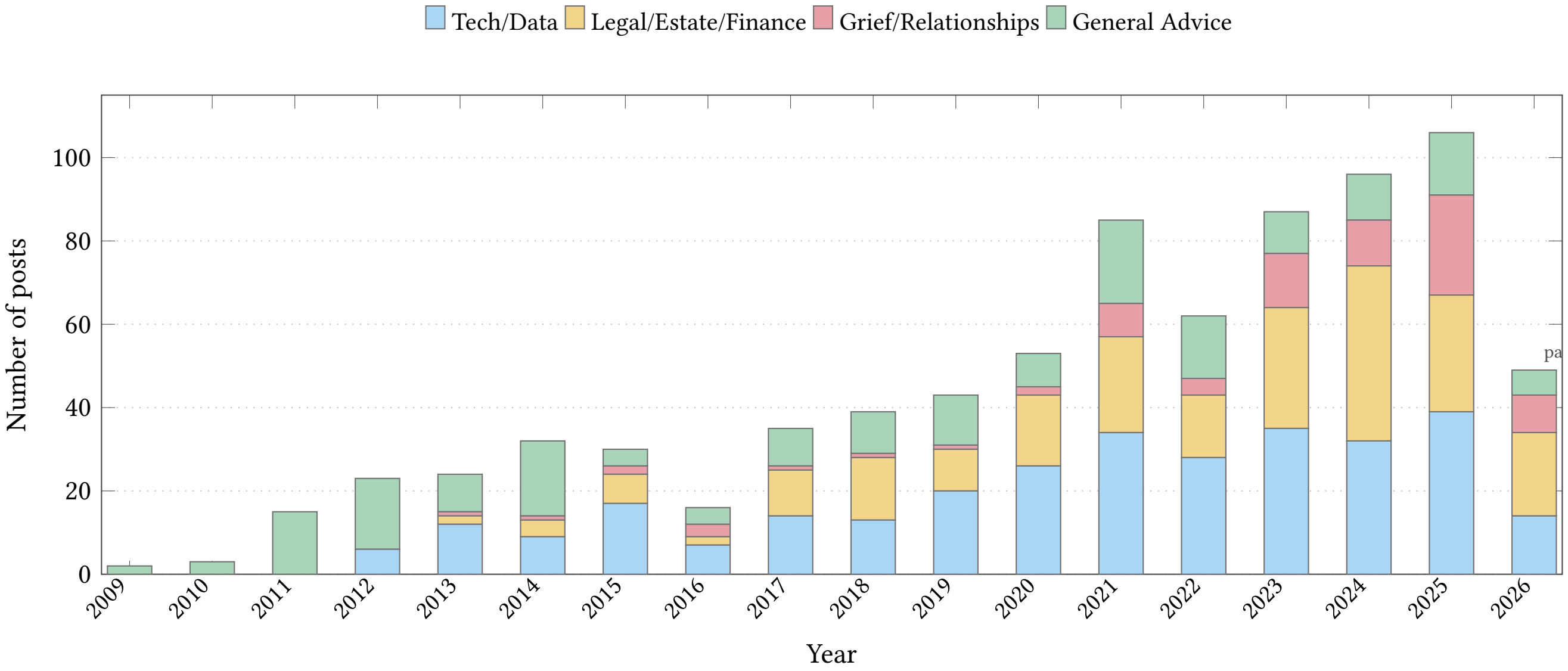

We collected public Reddit posts using JSON-based queries. For each post, we retained the post identifier, subreddit, timestamp, title, body text, score, number of comments, and URL. We did not retain usernames in the analysis dataset used for reporting, and all results are presented in aggregate. When illustrative examples are used, we paraphrase post content rather than quoting verbatim to reduce searchability and re-identification risk.

Because users rarely use technical terms such as \textit{post-mortem privacy}, our search strategy relied on a matrix of mortality-related language combined with digital account, access, and legacy terms. Our primary queries utilized exact phrases like ``digital legacy'' and ``dead man switch,'' alongside compound searches pairing mortality states with digital assets (e.g., ``passed away'' AND ``password''). To improve recall, we applied a secondary filtering pass retaining any post containing at least one mortality-related term and at least one digital term. The complete search strings and filtering terms are detailed in Table~\ref{tab:corpus_details}. The posts were retrieved on April 24, 2026. The initial search returned $3,990$ records across the ten subreddits: 

\texttt{legaladvice} (827), \texttt{personalfinance} (716), \texttt{EstatePlanning} (581), \texttt{relationships} (434), \texttt{GriefSupport} (411), \texttt{AskReddit} (359), \texttt{techsupport} (314), \texttt{NoStupidQuestions} (229), \texttt{DataHoarder} (85), and \texttt{privacy} (34). 

Since the same post could appear in multiple queries, we removed duplicates, resulting in $2,984$ unique posts for screening.

\subsection{Scope and Screening}
\label{ssec:screening}

We manually screened retrieved posts for relevance to post-mortem digital privacy using two inclusion criteria. First, posts had to involve a mortality context, including death, dying, bereavement, after-death planning, inheritance, posthumous disclosure, or digital remains. Second, they had to involve a digital, privacy, security, or data-governance issue. This included post-mortem access to accounts or devices, preservation of digital memories or remains, account deletion or memorialization, planned post-mortem access, dead man's switch scenarios, unauthorized access or fraud, and digital evidence or records needed after death.

After removing duplicates, we screened the remaining $2,984$ posts against the two inclusion criteria, excluding discussions without a post-mortem context or a substantive digital privacy, security, or governance issue. This included posts about general probate, inheritance, debt, grief, or technical difficulties without a relevant digital component. The screening process resulted in $800$ posts for analysis. The search was designed to capture a broad range of potentially relevant discussions, so many initially retrieved posts fell outside the study's scope. The final subreddit distribution was \texttt{techsupport} (231), \texttt{legaladvice} (123), \texttt{AskReddit} (102), \texttt{NoStupidQuestions} (86), \texttt{GriefSupport} (74), \texttt{personalfinance} (60), \texttt{DataHoarder} (52), \texttt{EstatePlanning} (42), \texttt{privacy} (23), and \texttt{relationships} (7). Figure~\ref{fig:year-subreddit-stacked} shows the temporal distribution of the final corpus by subreddit group. The corpus spans 2009--2026, with most posts appearing after 2020 and with contributions from technical, legal/estate/finance, grief/relationship, and general-advice communities. The 2026 count reflects a partial year.

\subsection{Coding}
\label{ssec:coding}
We coded each post using a structured codebook designed to capture the sociotechnical components of post-mortem digital privacy problems. Our approach followed qualitative content analysis, combining deductive categories derived from our research questions with inductive refinement during screening~\cite{krippendorff2018content,hsieh2005three}. The research questions informed the initial dimensions: digital assets (RQ1), claiming actors (RQ2), privacy tensions, access barriers, and risks (RQ3), and policy gaps (RQ4). We refined these dimensions through constant comparison across cases to capture recurring issues, including the actions users wanted to perform and the emotional circumstances surrounding their requests~\cite{glaser1965constant}.

The final codebook, detailed in Table~\ref{tab:codebook}, consists of eight dimensions. These dimensions capture the digital remains involved, the actors making claims, the actions requested, and the associated privacy tensions, barriers, policy gaps, emotional contexts, and risks. They provide a consistent structure for examining the different aspects of post-mortem digital privacy and security problems. The posts were initially coded by one researcher, and the coding was subsequently reviewed by a second author. Disagreements in label assignments were discussed and resolved through consensus. Since the posts were not independently coded by multiple researchers, we did not calculate inter-rater reliability statistics.

\begin{table}[t]
\centering
\caption{Coding dimensions used in the content analysis.}

\label{tab:codebook}
\small
\begin{tabular}{p{0.22 \linewidth}p{0.7\linewidth}}
\toprule
\textbf{Dimension} & \textbf{Description} \\
\midrule
\code{digital_asset} 
& Main digital object, account, system, or data type involved in the post-mortem privacy or security issue. \\
\addlinespace

\code{actor_requesting_access} 
& Person or entity attempting to access, control, preserve, delete, transfer, or manage the deceased or dying person's digital asset. \\
\addlinespace

\code{desired_action} 
& Primary action the poster wants to perform, or wants someone else to perform, regarding the digital asset. \\
\addlinespace

\code{privacy_tension} 
& Main conflict between privacy/security and another value or need, such as grief, memory, legal authority, fraud prevention, or evidence. \\
\addlinespace

\code{barrier} 
& Main obstacle preventing the desired action. \\
\addlinespace

\code{policy_gap} 
& Broader governance, legal, platform, or design failure revealed by the case. \\
\addlinespace

\code{emotional_context} 
& Social or emotional situation surrounding the post. \\
\addlinespace

\code{risk_type} 
& Main risk, harm, or insecurity described in the post. \\
\addlinespace

\bottomrule

\end{tabular}

\end{table}

To operationalize this framework for cross-tabular analysis, we used a dominant-label coding strategy. When multiple labels were plausible for a single dimension, we assigned the label that best represented the central issue in the post. This meant that each post received exactly one label for each dimension, allowing us to compare all 800 posts using a consistent set of categories. The resulting one-label-per-dimension structure also avoids double-counting in frequency counts and ensures that the chi-square tests and Cramer's $V$ effect sizes are defined over mutually interpretable categories. In this sense, dominant-label coding provides the basis for the cross-tabulations in Section~\ref{sec:findings}, allowing them to represent the corpus-level structure as a coherent whole.

This coding choice simplifies cases that involve multiple assets, actors, tensions, or risks. A post describing a survivor recovering photos from a locked phone, for instance, might also raise concerns about a financial account and fraud, but dominant-label coding records only the asset and risk judged to be most central to the case. Multi-label coding could instead capture how these dimensions co-occur within individual posts. The strong pairwise associations shown in Figure~\ref{fig:cramers-matrix} capture relationships between dominant labels but cannot capture co-occurring labels within each dimension. We therefore see multi-label coding as a natural extension of the present analysis, while dominant-label coding provides a consistent basis for establishing the corpus-level structure reported here.

\subsection{Analysis}
\label{ssec:analysis}
We analyzed the coded corpus using descriptive frequencies and pairwise associations. We computed frequencies for each coding dimension to identify dominant categories, then calculated bias-corrected Cramer's $V$ for all 28 unique pairs of the eight dimensions to characterize their associations~\cite{cramer1946mathematical}. We also examined five theoretically relevant cross-tabulations in greater detail:

\texttt{digital\_asset} by \texttt{desired\_action},
\texttt{actor\_requesting\_access} by \texttt{desired\_action},
\texttt{privacy\_tension} by \texttt{digital\_asset},
\texttt{barrier} by \texttt{desired\_action}, and
\texttt{policy\_gap} by \texttt{privacy\_tension}.

These analyses identified patterns within the observed corpus. We interpret the associations descriptively, without treating them as causal or population-level estimates. The results inform the post-mortem digital governance framework presented in Section~\ref{sec:framework}.


\section{Findings}
\label{sec:findings}
We organize the findings around our four research questions. Across the 800-post corpus, post-mortem digital privacy problems spanned account access, memorialization, data recovery, fraud prevention, estate administration, and evidence preservation. Table~\ref{tab:top-frequencies} summarizes the dominant labels across the coded dimensions.

\begin{table}[t]
\centering
\small
\setlength{\tabcolsep}{4pt}
\renewcommand{\arraystretch}{0.95}
\caption{Most frequent labels across key coding dimensions.}
\label{tab:top-frequencies}
\begin{tabular}{@{}>{\raggedright\arraybackslash}p{0.22\linewidth}p{0.75\linewidth}@{}}
\toprule
\textbf{Dimension} & \textbf{Most frequent labels} \\
\midrule

Digital asset 
& Phone/device: 239 (29.9\%); Social media profile: 135 (16.9\%); Financial account: 100 (12.5\%). \\

\addlinespace

Actor 
& Child: 229 (28.6\%); Extended family: 122 (15.2\%); Self-planning: 109 (13.6\%). \\

\addlinespace

Desired action 
& Recover: 169 (21.1\%); Access: 141 (17.6\%); Plan ahead: 98 (12.2\%). \\

\addlinespace

Privacy tension 
& Security vs. grief: 123 (15.4\%); Fraud prevention vs. access: 122 (15.3\%); Planning vs. uncertainty: 103 (12.9\%). \\

\addlinespace

Barrier 
& Locked device/account: 157 (19.6\%); Platform policy: 98 (12.3\%); Technical recovery issue: 96 (12.0\%). \\

\addlinespace

Policy gap 
& Device access unsupported: 243 (30.4\%); No digital legacy plan: 109 (13.6\%); Platform process unclear: 105 (13.1\%). \\

\addlinespace

Emotional context
& Memorialization/remembrance: 173 (21.6\%); Estate administration: 140 (17.5\%); Grief/bereavement: 110 (13.8\%). \\

\addlinespace

Risk type 
& Data loss: 393 (49.1\%); Financial loss: 126 (15.8\%); None/unclear: 106 (13.2\%). \\

\bottomrule
\end{tabular}
\end{table}

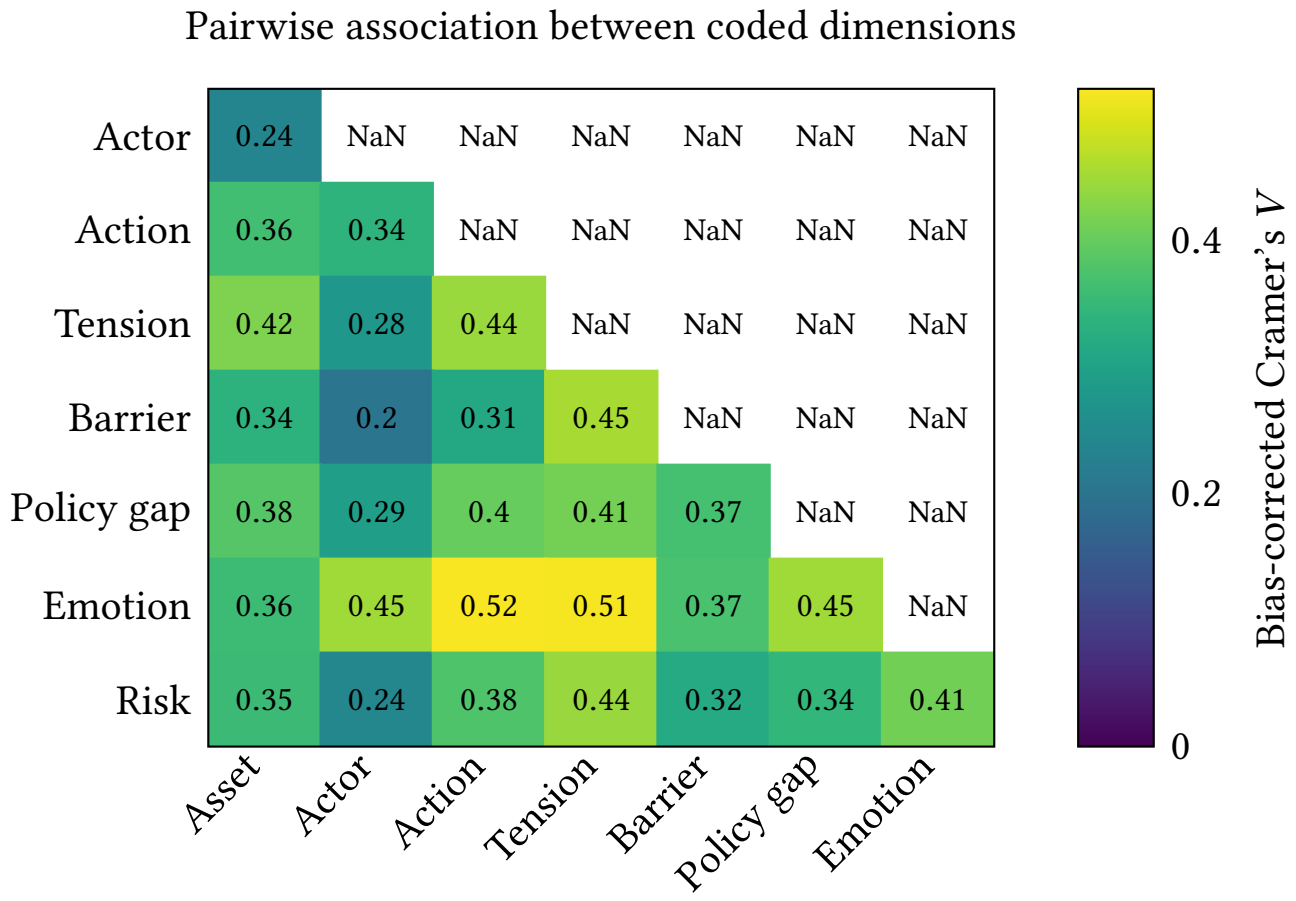
\begin{figure}[t]
\centering
\Description{Lower-triangular heatmap showing all 28 pairwise associations among eight coded dimensions using bias-corrected Cramer's V. Values range from approximately 0.20 to 0.52, with darker purple indicating weaker associations and brighter yellow-green indicating stronger associations. The strongest associations involve emotional context with desired action and privacy tension, followed by privacy tension with access barriers and emotional context with policy gaps.}
\begin{tikzpicture}
\begin{axis}[
    width=0.8\linewidth,
    height=0.7\linewidth,
    xmin=-0.5, xmax=6.5,
    ymin=-0.5, ymax=6.5,
    enlargelimits=false,
    axis on top,
    xtick={0,1,2,3,4,5,6},
    xticklabels={Asset,Actor,Action,Tension,Barrier,Policy gap,Emotion},
    ytick={0,1,2,3,4,5,6},
    yticklabels={Risk,Emotion,Policy gap,Barrier,Tension,Action,Actor},
    x tick label style={rotate=45,anchor=east,font=\small},
    y tick label style={font=\small},
    tick style={draw=none},
    point meta min=0,
    point meta max=0.52,
    colormap/viridis,
    colorbar,
    colorbar style={
        ylabel={Bias-corrected Cramer's $V$},
        yticklabel style={font=\small},
        ylabel style={font=\small},
    },
    title={Pairwise association between coded dimensions},
    title style={font=\small},
]

\addplot[
    matrix plot*,
    mesh/cols=7,
    point meta=explicit,
    nodes near coords,
    every node near coord/.append style={
        font=\scriptsize,
        anchor=center,
        align=center,
        inner sep=0pt,
        text=black,
    },
]
table [meta=meta] {
x y meta
0 6 0.235
1 6 nan
2 6 nan
3 6 nan
4 6 nan
5 6 nan
6 6 nan

0 5 0.362
1 5 0.338
2 5 nan
3 5 nan
4 5 nan
5 5 nan
6 5 nan

0 4 0.419
1 4 0.277
2 4 0.442
3 4 nan
4 4 nan
5 4 nan
6 4 nan

0 3 0.335
1 3 0.202
2 3 0.313
3 3 0.452
4 3 nan
5 3 nan
6 3 nan

0 2 0.382
1 2 0.290
2 2 0.399
3 2 0.411
4 2 0.366
5 2 nan
6 2 nan

0 1 0.356
1 1 0.447
2 1 0.516
3 1 0.514
4 1 0.370
5 1 0.447
6 1 nan

0 0 0.354
1 0 0.241
2 0 0.376
3 0 0.440
4 0 0.316
5 0 0.343
6 0 0.408
};

\end{axis}
\end{tikzpicture}
\caption{Pairwise associations between coded dimensions, measured using bias-corrected Cramer's $V$. Only the lower triangle is shown because the matrix is symmetric.}
\label{fig:cramers-matrix}
\end{figure}

Figure~\ref{fig:cramers-matrix} summarizes the pairwise associations between the eight coded dimensions using bias-corrected Cramer's $V$. The matrix includes all 28 unique pairings and is interpreted descriptively. The strongest associations involved emotional context with desired action ($V=0.52$), emotional context with privacy tension ($V=0.51$), privacy tension with access barrier ($V=0.45$), emotional context with policy gap ($V=0.45$), and privacy tension with desired action ($V=0.44$). These patterns show that post-user security is shaped by what people are trying to do, why the request matters, what tension it creates, and what institutional pathway is available.

The following research questions examine the assets involved, claiming actors, conflicts arising from living-user security mechanisms, and resulting governance gaps.

\subsection{RQ1: Digital Assets that Become Post-Mortem Privacy Problems}
The most common digital asset in the corpus was a phone or device of the deceased individual. Of the 800 posts, 239 (29.9\%) involved phones or devices, followed by social media profiles (135, 16.9\%), financial accounts (100, 12.5\%), email or cloud accounts (58, 7.3\%), photos or videos (49, 6.1\%), passwords or credentials (49, 6.1\%), and messages or chats (46, 5.8\%). This distribution shows that post-mortem digital privacy is broader than the familiar problem of memorialized social media profiles~\cite{acker2014death,verhalen2021one}. In many cases, the central object was a locked phone, a damaged device, a cloud account, a password, or an account needed for financial/administrative tasks.

The prominence of phones and devices is important because these assets often function as gateways to other digital remains~\cite{harbinja2026digital,birnhack2022digital}. This pattern is visible in the coded data. Among the 239 phone or device posts, the most common desired actions were access (88 posts), recovery (70), deletion or closure (23), investigation (20), and preservation (17). The main barriers were locked devices or accounts (132 posts) and technical recovery issues (52), while the dominant risk was data loss (179 posts). These counts show that device cases frequently extended from hardware access into memory preservation, account recovery, estate administration, fraud prevention, and evidence access. For example, posts described survivors trying to unlock a deceased relative's phone to retrieve family photos, use a phone or phone number to complete account recovery, recover data from a damaged device, or preserve messages that might be relevant after a suspicious death.

The association between \code{digital_asset} and \code{desired_action} was moderate-to-strong (Cramer's $V = 0.362$), showing that post-mortem actions varied by asset type. Device, credential, and cloud cases centered on recovery or access, while social media profiles raised questions of preservation, deletion, memorialization, or identity control. Financial accounts primarily involved management, inheritance, fraud prevention, or closure. Asset type should therefore be a primary design consideration for post-user security. Memorialized profiles, locked phones, cloud archives, private messages, password managers, and financial accounts present distinct security problems. Systems and policies must identify the digital remain before determining who may act and what actions are permitted.

\subsection{RQ2: Actors and Claims of Post-Mortem Authority}
The actor attempting to act after death was usually someone with a social or practical connection to the deceased. Children were the largest actor category (229 posts, 28.6\%), followed by extended family (122, 15.2\%), self-planning cases (109, 13.6\%), unknown actors (78, 9.8\%), friends (74, 9.2\%), siblings (70, 8.8\%), spouses or partners (53, 6.6\%), and parents (17, 2.1\%). Executors or legal representatives appeared in only 15 posts (1.9\%). Taken together, socially connected actors, including children, parents, siblings, extended family, friends, and partners, accounted for 565 posts (70.6\%) of the corpus.

This distribution places social and practical responsibility alongside formal legal authority. Many posts involved actors who had a close relationship to the deceased or responsibility for resolving a post-death problem, even when they did not describe a formal legal role. Children described managing a parent's devices, accounts, bills, or memories. Siblings and extended family members described efforts to recover data, preserve photos, or resolve account issues. Friends and partners appeared in cases involving online traces, messages, memorialization, evidence, or emotional connection. Self-planning cases involved living users deciding what should happen to their accounts, passwords, data, or messages after death.

The association between \code{actor_requesting_access} and \code{desired_action} was moderate (Cramer's $V = 0.338$), indicating that different actors sought different forms of post-mortem action. Children most often sought recovery (51 posts), access (47), preservation (37), and management of bills or accounts (32). Extended family members most often sought access (39), recovery (33), deletion or closure (16), and misuse prevention (13). Self-planning cases were dominated by planning ahead (71). Friends most often sought recovery (27), investigation (12), and preservation (9), while spouses or partners most often sought access (13), recovery (12), and investigation (9). The actor's relationship to the deceased therefore shaped the type of claim being made.

These claims took several forms. Practical claims involved managing bills, closing accounts, recovering files, or handling estate-related tasks. Emotional claims centered on preserving photos, messages, voice recordings, or other digital traces of the deceased. Protective claims involved preventing fraud or unauthorized access, while evidentiary claims concerned preserving or recovering messages after suspicious or contested circumstances. Although formal legal authority appeared in relatively few posts, legal uncertainty still shaped many cases, particularly when platforms, devices, or financial accounts required proof of authority.

This points to a need for actor-sensitive governance. Policies centered on the account holder, a designated legacy contact, or a formal executor may miss many of the people who encounter post-mortem digital problems in practice. Yet broad survivor access would create privacy and abuse risks~\cite{choong2014posthumous,andreea2026post}. In post-user security, systems must therefore evaluate claims after the original user can no longer confirm, reject, or contextualize them. This requires mechanisms that distinguish legal authority, prior designation, practical responsibility, emotional proximity, and unauthorized access.

\subsection{RQ3: Conflicts Created by Living-User Security Mechanisms}
Post-mortem privacy conflicts often emerged when security mechanisms designed for living users continued operating after the user could no longer participate in them. The most common privacy tensions were security versus grief (123 posts, 15.4\%), fraud prevention versus practical access (122, 15.3\%), and planning versus uncertainty (103, 12.9\%). Passwords, device locks, account recovery rules, and platform access policies protected accounts during life, but after death they became harder to interpret. A locked account could protect the deceased person's privacy while also preventing survivors from preserving memories, managing accounts, responding to fraud, or recovering evidence~\cite{slaughter2015barriers,morse2022posthumous}.

The association matrix shows that \code{privacy_tension} was one of the most connected dimensions in the corpus (Figure~\ref{fig:cramers-matrix}). It was strongly associated with \code{emotional_context} (Cramer's $V = 0.514$), \code{barrier} ($V = 0.452$), \code{desired_action} ($V = 0.442$), \code{risk_type} ($V = 0.440$), \code{digital_asset} ($V = 0.419$), and \code{policy_gap} ($V = 0.411$). These associations indicate that privacy tensions were tied to the emotional setting of the case, the action being requested, the harm at stake, the asset involved, the barrier encountered, and the institutional response available.

The barrier codes show where these tensions became operational. The most common barrier was a locked device or account (157 posts, 19.6\%), followed by platform policy (98, 12.3\%) and technical recovery issues (96, 12.0\%). Other recurring barriers included missing passwords or credentials, two-factor or recovery problems, unclear legal authority, family conflict, and data that had already been deleted or lost. These barriers marked points where living-user security assumptions broke down: the user could no longer authenticate, approve recovery, reset credentials, provide consent, or explain what should happen to the data.

The coded risks show why stronger access control can produce new harms after death. The dominant risk type was data loss, appearing in 393 posts (49.1\%), followed by financial loss (126, 15.8\%), privacy violation (50, 6.2\%), emotional harm (43, 5.4\%), and legal risk (32, 4.0\%). The most common harm in the corpus was the inability to recover or preserve meaningful digital material. Posts described survivors unable to retrieve photos or messages from locked devices, recover accounts because a phone number or authentication app was unavailable, manage accounts after a death, or preserve records that might matter for family, financial, or evidentiary reasons.

Hence, the conflict is more specific than a choice between strict security and broad survivor access. Post-mortem cases involve competing risks: exposing the deceased's data, losing meaningful records, enabling fraud, blocking estate administration, or preventing evidence preservation. In post-user security, security continues after death while user participation in consent, appeal, recovery, delegation, and contextual judgment ends.

\subsection{RQ4: Governance Gaps in Post-Mortem Privacy and Security}
The coded policy gaps show where users reported difficulties navigating existing security and governance mechanisms. Unsupported device access was the most frequent category (243 posts, 30.4\%), followed by the absence of a digital legacy plan (109, 13.6\%), unclear platform processes (105, 13.1\%), fraud response gaps (77, 9.6\%), platform unresponsiveness (38, 4.8\%), and legal or jurisdictional uncertainty (35, 4.4\%). These reports do not necessarily indicate that relevant policies or mechanisms were absent. Some may also reflect difficulties finding, understanding, or using existing procedures~\cite{adhikari2025policypulse}. Therefore, our analysis identifies gaps experienced or perceived by users, without independently establishing whether each platform lacked the necessary mechanism.

The dominance of \code{device_access_not_supported} is important because many platform policies focus on account-level memorialization or closure~\cite{acker2014death,wang2025ephemeral,brubaker2016legacy}. Users often encountered post-mortem privacy problems before platform processes became available. Locked phones, unavailable recovery devices, missing passwords, damaged hard drives, or inaccessible archives could prevent survivors from accessing photos, messages, accounts, financial records, or evidence. Device-level failures thus constrained survivor actions before platform-level governance became relevant.

The recurring presence of \code{no_digital_legacy_plan} and \code{platform_process_unclear} shows the limits of both individual preparation and institutional process. Some posts involved users trying to plan ahead by deciding who should receive passwords, accounts, files, or messages after death. Others involved survivors trying to understand what a platform would allow after death, what documents were required, whether accounts could be closed or memorialized, and whether any form of access or export was possible. Across both kinds of cases, uncertainty about the available governance pathway compounded the access-control problem.

The association matrix shows that \code{policy_gap} was closely linked to the broader context of the case. It was strongly associated with \code{emotional_context} (Cramer's $V = 0.447$), \code{privacy_tension} ($V = 0.411$), and \code{desired_action} ($V = 0.399$). Governance gaps therefore varied by why the issue mattered, what conflict it created, and what action was being requested. Recovery and access cases often surfaced device or credential barriers; deletion, closure, and memorialization surfaced platform process gaps; fraud prevention surfaced weak posthumous identity protections; and investigation surfaced evidence-preservation gaps.

The policy implication is a shift from account-level access to purpose-limited governance. The cases favor narrower actions over all-or-nothing access: read-only access, download or export, account closure, fraud freeze, memorialization, billing management, evidence preservation, or trusted-contact notification. Each action carries distinct privacy, security, legal, and emotional stakes. The central governance question becomes which post-mortem actions are legitimate, for which actors, over which assets, and under what risk conditions. The next section synthesizes these dimensions into a post-mortem digital governance framework for post-user security.

\section{Post-Mortem Digital Governance Framework}
\label{sec:framework}

\begin{figure}[t]
\centering
\Description{Flowchart of the Post-Mortem Digital Governance Framework, arranged top to bottom. At the top, a box labeled "Post-user condition" states that the account holder can no longer authenticate, consent, recover access, object, or clarify intent. Below it, a dashed box labeled "Cross-cutting emotional context" lists grief, memorialization, estate administration, family conflict, and suspicious death, feeding into three side-by-side dimension boxes: "Digital remains" (what persists?), "Claiming actors" (who acts?), and "Post-mortem actions" (what is sought?). Each of these connects downward to a second row of three dimension boxes: "Governance tensions" (what values conflict?), "Access barriers" (what blocks resolution?), and "Policy gaps" (what is unsupported?). All three boxes in the second row feed into a dashed box labeled "Cross-cutting risk type," listing data loss, fraud, privacy violation, financial loss, legal risk, and emotional harm. This risk box flows into a final box at the bottom labeled "Post-mortem digital governance," describing Purpose-limited, asset-specific, actor-sensitive, and context-aware mechanisms. Light arrows also connect the three dimension boxes horizontally within each row, showing a secondary relationship between digital remains and claiming actors, and between claiming actors and post-mortem actions, as well as between governance tensions and access barriers, and between access barriers and policy gaps.}
\definecolor{PostUserBlue}{HTML}{DCEAF7}
\definecolor{EmotionLavender}{HTML}{E8DDF5}
\definecolor{RiskPeach}{HTML}{F7E1D2}
\definecolor{GovernanceGreen}{HTML}{DDEEDC}
\definecolor{OutcomeBlue}{HTML}{D6E4F0}
\definecolor{LineGray}{HTML}{4A4A4A}

\resizebox{\linewidth}{!}{
\begin{tikzpicture}[
    node distance=0.75cm and 0.75cm,
    every node/.style={font=\small, align=center},
    condition/.style={
        rectangle,
        rounded corners,
        draw=LineGray,
        thick,
        fill=PostUserBlue,
        text width=6.6cm,
        minimum height=0.9cm,
        inner sep=6pt
    },
    layeremotion/.style={
        rectangle,
        rounded corners,
        draw=LineGray,
        dashed,
        thick,
        fill=EmotionLavender,
        text width=6.6cm,
        minimum height=0.75cm,
        inner sep=5pt
    },
    layerrisk/.style={
        rectangle,
        rounded corners,
        draw=LineGray,
        dashed,
        thick,
        fill=RiskPeach,
        text width=6.6cm,
        minimum height=0.75cm,
        inner sep=5pt
    },
    dim/.style={
        rectangle,
        rounded corners,
        draw=LineGray,
        thick,
        fill=GovernanceGreen,
        text width=2.1cm,
        minimum height=0.95cm,
        inner sep=5pt
    },
    outcome/.style={
        rectangle,
        rounded corners,
        draw=LineGray,
        thick,
        fill=OutcomeBlue,
        text width=6.6cm,
        minimum height=0.9cm,
        inner sep=6pt
    },
    arrow/.style={-{Latex[length=2mm]}, thick, draw=LineGray},
    softarrow/.style={-{Latex[length=2mm]}, thick, draw=LineGray!65}
]

\node[condition] (postuser) {
\textbf{Post-user condition}\\
The account holder can no longer authenticate, consent, recover access, object, or clarify intent.
};

\node[layeremotion, below=0.65cm of postuser] (emotion) {
\textbf{Cross-cutting emotional context}\\
grief, memorialization, estate administration, family conflict, suspicious death
};

\node[dim, below=0.8cm of emotion, xshift=-2.6cm] (asset) {
\textbf{Digital\\remains}\\
What persists?
};

\node[dim, right=0.55cm of asset] (actor) {
\textbf{Claiming\\actors}\\
Who acts?
};

\node[dim, right=0.55cm of actor] (action) {
\textbf{Post-mortem\\actions}\\
What is sought?
};

\node[dim, below=0.7cm of asset] (tension) {
\textbf{Governance\\tensions}\\
What values conflict?
};

\node[dim, right=0.55cm of tension] (barrier) {
\textbf{Access\\barriers}\\
What blocks resolution?
};

\node[dim, right=0.55cm of barrier] (gap) {
\textbf{Policy\\gaps}\\
What is unsupported?
};

\node[layerrisk, below=0.8cm of barrier] (risk) {
\textbf{Cross-cutting risk type}\\
data loss, fraud, privacy violation, financial loss, legal risk, emotional harm
};

\node[outcome, below=0.65cm of risk] (governance) {
\textbf{Post-mortem digital governance}\\
Purpose-limited, asset-specific, actor-sensitive, and context-aware mechanisms.
};

\draw[arrow] (postuser) -- (emotion);
\draw[arrow] (emotion.south) -- ++(0,-0.25) -| (asset.north);
\draw[arrow] (emotion.south) -- ++(0,-0.25) -| (actor.north);
\draw[arrow] (emotion.south) -- ++(0,-0.25) -| (action.north);

\draw[softarrow] (asset) -- (actor);
\draw[softarrow] (actor) -- (action);

\draw[arrow] (asset) -- (tension);
\draw[arrow] (actor) -- (barrier);
\draw[arrow] (action) -- (gap);

\draw[softarrow] (tension) -- (barrier);
\draw[softarrow] (barrier) -- (gap);

\draw[arrow] (tension.south) -- ++(0,-0.25) -| (risk.north);
\draw[arrow] (barrier) -- (risk);
\draw[arrow] (gap.south) -- ++(0,-0.25) -| (risk.north);

\draw[arrow] (risk) -- (governance);

\end{tikzpicture}
}
\caption{Post-Mortem Digital Governance Framework. The framework models post-mortem privacy as a governance problem that begins when the account holder can no longer act, while digital assets, emotional stakes, risks, and institutional obligations continue.}
\label{fig:framework}
\end{figure}
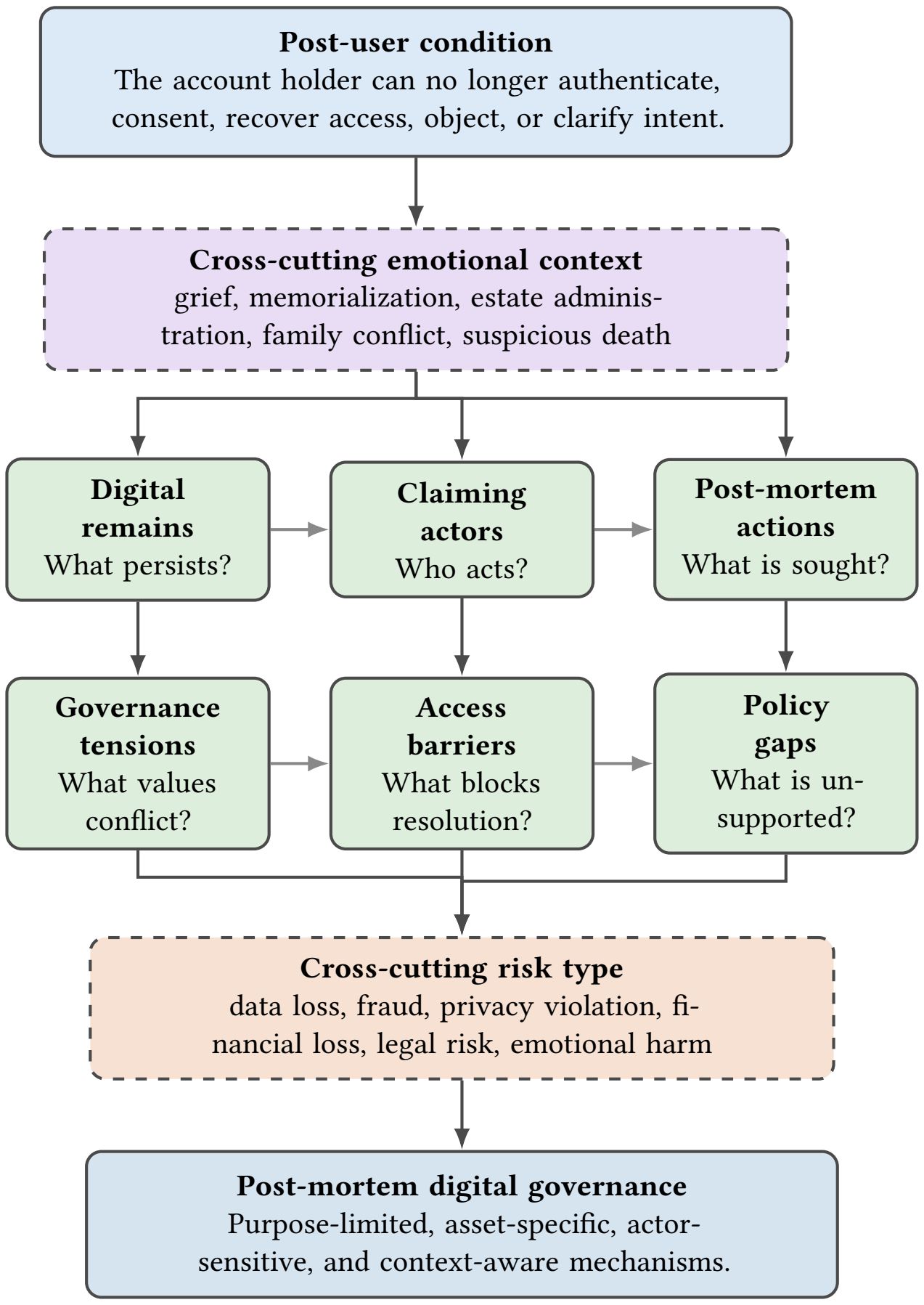

We synthesize the findings into a \textit{Post-Mortem Digital Governance Framework}, shown in Figure~\ref{fig:framework}. Derived from the coding dimensions, it organizes post-mortem requests around six governance dimensions: digital remains, claiming actors, post-mortem actions, governance tensions, access barriers, and policy gaps. Emotional context and risk type operate as cross-cutting layers. These dimensions help examine who is requesting an action, what is at stake, and where existing governance mechanisms fall short.

\subsection{Framework Dimensions}
\label{ssec:framework-dimensions}

The six dimensions form a governance sequence. A claiming actor seeks an action over a digital remain, creating tensions, encountering barriers, and potentially exposing policy gaps. These dimensions show how an individual access request becomes a broader question of authority, risk, and institutional response.

\textbf{Digital remains} identify what persists after death, including phones, social media profiles, financial accounts, cloud archives, messages, photos, credentials, subscriptions, or digital evidence. Asset type shapes the action requested, the barrier encountered, and the policy gap exposed. A locked phone creates different governance questions from a memorialized profile or a financial account.

\textbf{Claiming actors} identify who attempts to act when the account holder cannot. These actors include children, partners, siblings, extended family, friends, executors, platforms, suspicious actors, and living users planning for their own death. The framework treats authority as social, legal, emotional, and practical. This reflects the finding that socially connected actors appeared far more often than formal legal representatives.

\textbf{Post-mortem actions} identify what the actor seeks to do. The cases included recovery, access, preservation, deletion, memorialization, fraud prevention, account management, investigation, and advance planning. This dimension moves governance toward purpose-limited actions. A survivor may need to retrieve photos, close a subscription, freeze an account, preserve evidence, or memorialize a profile without receiving full account control.

\textbf{Governance tensions} identify the values in conflict. Post-mortem cases often required balancing privacy with grief, fraud prevention with practical access, evidence with dignity, and platform policy with survivor need. These tensions arise because the deceased user's data may remain sensitive, socially meaningful, financially relevant, or evidentiary after the user can no longer express preferences.

\textbf{Access barriers} identify what blocks resolution. These include locked devices, missing credentials, two-factor recovery problems, unclear legal authority, platform rules, technical recovery failures, family conflict, and lost or deleted data. In the corpus, these barriers marked points where living-user security assumptions broke down: the user could no longer authenticate, reset credentials, approve recovery, or clarify intent.

\textbf{Policy gaps} identify perceived or actual institutional or technical limitations, including unsupported device access, absent legacy planning, unclear platform processes, fraud response and evidence-preservation gaps, and cross-jurisdictional uncertainty. They reveal limitations in pathways for legitimate post-mortem action.

\begin{table*}[t]
\centering
\small
\caption{Applying the framework to platform and policy design.}
\label{tab:policy-design}
\begin{tabular}{>{\raggedright\arraybackslash}p{0.15\linewidth}p{0.23\linewidth}p{0.29\linewidth}p{0.24\linewidth}}
\toprule
\textbf{Design question} & \textbf{Account-centric approach} & \textbf{Observed limitation} & \textbf{Post-user response} \\
\midrule
What action is requested?
& Grants access, denies access, memorializes, or deletes.
& Survivors often need narrower actions.
& Support read-only access, export, closure, fraud freeze, evidence preservation, and notification. \\
\addlinespace
What asset is involved?
& Treats the account as the primary unit.
& Devices, cloud archives, messages, credentials, and financial accounts create different risks.
& Use asset-specific pathways. \\
\addlinespace
Who is acting?
& Prioritizes the account holder, legacy contact, or legal representative.
& Many cases involve children, partners, siblings, friends, or practical caretakers.
& Distinguish legal, designated, practical, emotional, and suspicious claims. \\
\addlinespace
What risk and context are present?
& Focuses mainly on unauthorized disclosure.
& Data loss, financial loss, emotional harm, fraud, and evidence loss also matter, and the same request can carry different stakes depending on its emotional context.
& Evaluate exposure, loss, misuse, fraud, and preservation together, in light of the surrounding emotional context. \\
\bottomrule
\end{tabular}
\end{table*}

\subsection{Cross-Cutting Context: Emotion and Risk}
\label{ssec:framework-crosscutting}
Emotional context and risk type operate across the six governance dimensions, shaping how post-mortem requests are understood and evaluated. Our findings show that emotional context was strongly associated with desired action, privacy tension, and policy gap, while risk type was closely linked to privacy tension (Figure~\ref{fig:cramers-matrix}). These relationships suggest that similar requests may involve different concerns depending on the circumstances in which they arise. For example, accessing a deceased person's phone may involve recovering family photographs, managing financial obligations, or preserving evidence after a suspicious death. Although the asset and requested action may be similar, the emotional circumstances, potential harms, and appropriate governance responses can differ considerably. A request motivated by grief may primarily involve concerns about losing meaningful memories, while an investigation may raise questions about evidence preservation, privacy, and access authority. Considering emotion and risk alongside the six dimensions therefore helps the framework capture the circumstances surrounding a request, without assuming that the same action should lead to the same outcome in every case.

\subsection{Using the Framework}
\label{ssec:using-framework}
The framework helps examine post-mortem requests and identify gaps in governance processes. Consider a child seeking photographs from a deceased parent's locked phone. The device and the child's relationship describe the request but do not establish whether access should be granted. Other considerations include the information sought, potential exposure of private data, technical restrictions, and available recovery procedures. This distinguishes retrieving specific photographs from unrestricted device access~\cite{khadka2026privacy, khadka2026grant}. The same approach applies to account closure, memorialization, fraud prevention, or evidence preservation, where actors, risks, and permissible actions may differ.

The framework is not intended to replace legal or institutional judgment or determine the correct outcome of a dispute. Its primary contribution is to make the considerations behind these decisions explicit and identify where existing mechanisms fail to address them. By connecting the asset, actor, action, tension, barrier, policy gap, emotional context, and risk, it provides a structured way to examine post-user security as a governance problem.

These considerations inform four design commitments: purpose-limited, asset-specific, actor-sensitive, and context-aware governance, which Section~\ref{sec:policy_design} develops in detail. Before discussing these commitments, the case studies below illustrate how real disputes can be examined through the framework's six dimensions.

\subsection{Applying the Framework: Case Studies}
\label{ssec:worked-example}

We trace two German court cases concerning inherited social media accounts, applying the framework's six dimensions to each. We identify these cases through a targeted search for judicial rulings on post-mortem digital account access, separate from the Reddit search process described in Section~\ref{ssec:corpus}. 

In 2018, the parents of a deceased teenager sought access to her Facebook account to understand her death and defend against a train operator's damages claim~\cite{loc2018facebook}. The Federal Court of Justice (Bundesgerichtshof, BGH) held that the account and its contents pass to heirs under ordinary inheritance law, rejecting Facebook's argument that third-party correspondence confidentiality barred access~\cite{loc2018facebook}. A 2020 follow-up ruling clarified that heirs must receive access equivalent to that of the deceased during their lifetime, without the right to actively operate the account~\cite{noerr2025inheritance, loc2020clarifies}.

A separate case decided in 2024 extended this reasoning further. After a television personality died in 2019, his wife, as sole heir, continued using his Instagram account until the platform placed it into memorial status, which blocked further access~\cite{noerr2025inheritance}. A lower court initially granted her only read access; the Oldenburg Higher Regional Court (Oberlandesgericht Oldenburg) overturned that ruling, holding that heirs are entitled not only to view but to actively continue using an inherited account~\cite{noerr2025inheritance}.

Read through our framework, the two cases separate two permissions that platform policy usually bundles together: viewing an account's contents and actively operating the account. The \textit{digital remain} is a social media account and its associated content. The \textit{claiming actor} is a close family member recognized as a legal heir rather than a platform-designated legacy contact. The \textit{post-mortem action} is where the cases diverge. The 2018 and 2020 rulings give heirs read access equivalent to the deceased's but withhold the right to operate the account. The 2024 ruling grants continued active use. The \textit{governance tension} sets the platform's interest in confidentiality and memorialization against the heirs' inheritance rights. The \textit{access barrier} was the platform's own account terms and memorialization policy, which courts had to override through inheritance law. The \textit{policy gap} is that account-level policy offers binary options such as memorialization or deletion, and so cannot express the distinction the courts drew.

The main takeaway for platform design is that viewing and operating should be separate permissions. Viewing exposes content the deceased and their correspondents have already exchanged. Operating lets a claimant post, message, and present themselves under the deceased's identity, which creates new content and new interactions with third parties. These are different acts with different risks, and the courts treated them as such: within the same legal system, one claimant received the first permission without the second, and another received both. A platform offering only memorialization or deletion cannot grant one without the other, so heirs had to secure each permission through litigation spanning six years and two platforms. The cases do not settle who should hold either permission. That depends on the applicable jurisdiction. German inheritance law treats the account as part of the estate, and other legal systems may assign these rights differently. Platform mechanisms should therefore make the two permissions separable and leave the question of who may receive them to applicable law, rather than having that question resolved case by case in court.

\section{Designing Policy for Post-User Security}
\label{sec:policy_design}

The cases above illustrate what happens when platforms leave governance decisions to litigation instead of embedding them in policy. Our framework can guide platform and policy design by shifting the unit of analysis~\cite{das2019privacy}. Many post-mortem mechanisms focus on account-level outcomes such as granting or denying access, deleting accounts, memorializing profiles, or recognizing legacy contacts~\cite{fusco2024ritual, orita2022inheritance, acker2014death, thangaraj2025s, adhikari2023evolution}. Our findings suggest these outcomes are too coarse for post-user security. Table~\ref{tab:policy-design} shows how the framework translates account-centric assumptions into post-user governance responses. We organize these around four design commitments: purpose-limited actions, asset-specific governance, actor-sensitive legitimacy, and context-aware risk assessment.

\paragraph{\textbf{Purpose-Limited Actions}}
Post-user governance should distinguish requested actions from full account control. The corpus included requests to recover photos, export files, close accounts, prevent fraud, manage bills, preserve evidence, memorialize profiles, and plan future disclosure. These actions require different permissions. Closing a billing account does not require access to private messages; freezing an account against fraud does not require content disclosure; and preserving evidence may require retention before access. This motivates mechanisms such as read-only or export-only access, account closure, fraud freezes, trusted-contact notifications, and preservation holds. The German inheritance cases in Section~\ref{ssec:worked-example} show courts making a similar distinction between access and active use, without direct platform support.

\paragraph{\textbf{Asset-Specific Governance}}

Asset type should determine the available pathway. A social media profile may require memorialization or visibility controls, while a cloud archive may require export or selective preservation. A financial account may require closure, transfer, or fraud response; a device may involve local storage, encryption, authentication apps, and recovery channels. This is critical because many corpus cases began with devices or credentials before survivors could reach a platform-level process.

\paragraph{\textbf{Actor-Sensitive Legitimacy and Abuse Resistance}}

Post-user governance needs to evaluate who is making the claim without treating all survivor requests alike. Legal representatives, legacy contacts, children, partners, friends, and suspicious actors may each have different relationships to the deceased and different legitimate actions. Verification of identity should therefore be separated from authorization of action. A person may be verified as a relative without being authorized to read private messages. Fallback pathways are also needed when the user did not plan ahead, but these pathways should be scoped, logged, reviewable, and limited to the minimum action necessary.

\paragraph{\textbf{Context-Aware Risk Assessment}}

Post-user governance should also account for the emotional context and risk type surrounding a request. The same action can carry different stakes depending on whether the case involves memorialization, estate administration, fraud prevention, family conflict, or suspicious death. A request to preserve messages, for example, may involve emotional memory in one case and evidentiary risk in another. Platforms and policies should therefore evaluate exposure, loss, fraud, emotional harm, and evidence preservation before selecting a response.

These commitments operationalize the framework. Purpose-limited mechanisms address the requested action, asset-specific governance identifies the digital remain, actor-sensitive legitimacy considers who makes the claim, and context-aware risk assessment addresses the emotional stakes and potential harms.

These commitments extend beyond individual platforms. Policymakers and institutions, including national security agencies, might encounter data left behind by users who are no longer available to account for it, whether through death, departure, or account abandonment. Such deserted data is often handled through general retention or disposal policy rather than through mechanisms sensitive to what the data is, who might have a legitimate claim to it, and what risks its retention or deletion presents. The same four commitments we propose for platforms, purpose-limited handling, asset-specific treatment, actor-sensitive review, and context-aware risk assessment, may also apply to institutional custodians of deserted data, and offer a starting point for governance beyond the platform-user relationship this paper primarily examines.

\section{Discussion and Implications}
\label{sec:discussion}

\subsection{Security After the User}
Post-mortem digital systems expose a limitation of account-centric security. Authentication, recovery, consent, fraud response, and appeal typically depend on an active user, yet the mechanisms governing accounts and data continue operating after that user can no longer participate~\cite{doyle2023digital,acker2014death,birnhack2022digital,harbinja2026digital,brubaker2016legacy}. This creates a need for governance mechanisms that can evaluate post-mortem requests without relying on the account holder to authorize, contest, or clarify them. The challenge is determining who may act on the account, what actions they should be permitted to perform, and how the privacy and security interests of the deceased and other affected individuals should be protected.

Our findings show that post-user security extends beyond access control. The association matrix reveals relationships among emotional context, desired action, privacy tension, barriers, and policy gaps, linking request circumstances to the difficulties encountered. A locked device or failed recovery request may involve preserving memories, managing financial obligations, or recovering evidence, but could also expose private information or enable unauthorized access. Granting access therefore cannot be the sole measure of a successful security outcome. Preventing disclosure may protect privacy while risking data loss, unresolved obligations, or lost evidence. Post-user security must consider harms from both granting and denying access, alongside the legal and institutional processes available for resolution.

\subsection{Data Loss as a Post-Mortem Privacy Harm}

A second implication concerns the meaning of privacy harm. Security and privacy discussions often foreground exposure, unauthorized access, disclosure, or misuse~\cite{kohl2022post, smith1996information, solove2005taxonomy, malhotra2004internet, tazi2024sok}. At the same time, privacy can also depend on whether information is allowed to become obscure over time~\cite{bishop2013forgive, hutt2023right}. In our corpus, however, the dominant risk was data loss, showing that post-user security should balance obscurity and preservation rather than treating either as universally desirable.

This is especially important for digital remains that have emotional, administrative, or evidentiary value. Photos, messages, voice recordings, account records, and device contents may matter to survivors precisely because they are personal. Strong access controls can protect such material from misuse, but they can also make it permanently unavailable when no post-user pathway exists. Post-user security therefore requires evaluating exposure and loss together. A system that prevents unauthorized access while permanently blocking legitimate preservation may still produce harm.

Not all post-mortem data carries equal weight, however. Much of what a deceased person leaves behind is ordinary and ephemeral, including routine messages, browsing history, and minor account activity whose relevance to survivors fades over time. In our corpus, preservation mattered most for specific records, including legal records needed for estate or fraud matters, financial records tied to ongoing obligations, memorial content with lasting emotional significance, and records related to active or contested circumstances of death. Post-user security therefore does not require preserving all digital remains equally. It requires distinguishing consequential losses from information whose relevance naturally fades and designing governance mechanisms accordingly.

\subsection{Planning Helps, but Cannot Carry the Whole System}

Legacy contacts, digital wills, inactive-account managers, and password managers can reduce post-mortem uncertainty~\cite{thangaraj2025s, bahri2015happens, schafer2023dickens, elliott2014death}. However, our findings suggest that planning cannot be the only foundation for post-user security. Many cases involved absent planning, unclear instructions, inaccessible recovery channels, or sudden death. Others involved actors who were socially responsible but not formally designated.

A governance model that depends entirely on prior configuration will leave many cases unresolved. Post-user security therefore needs fallback pathways for situations where the user left no usable instructions. These pathways should be narrower and more cautious than ordinary account recovery. They may include document-based review, limited-purpose requests, preservation holds, fraud freezes, delayed disclosure, and escalation for contested cases. The challenge is to support legitimate post-mortem needs without creating an easy route for surveillance, coercion, family conflict, or opportunistic account takeover~\cite{gupta2024really}.

\subsection{Threat Modeling Post-Mortem Access}
Post-mortem governance requires explicit threat modeling because post-user security involves competing concerns around privacy, grief, fraud prevention, evidence preservation, and estate administration~\cite{pieters2011reducing}. Survivor requests are not automatically legitimate, just as refusal is not automatically protective~\cite{holt2026post,holt2021personal}. A malicious actor may claim bereavement to obtain access, while a family member may seek private information that the deceased would not have shared. Platforms may also disclose information about third parties embedded in messages, photos, or shared accounts~\cite{conti2025electronic,brubaker2016legacy,annas2005family}. At the same time, rigid denial may enable fraud, destroy evidence, or leave financial obligations unresolved~\cite{birnhack2022digital,tkach2024model}.

These risks vary with the purpose and circumstances of each request. The same action, such as preserving messages or accessing a device, may serve grief work, estate administration, fraud response, or evidence preservation, with each context presenting different risks of disclosure, denial, delay, and loss. Therefore, post-user security should emphasize scoped authority and minimum necessary action. Systems should separate verification from authorization, since establishing a relationship to the deceased does not automatically justify full access. They should distinguish preservation from disclosure, since retaining data for later review may be appropriate even when immediate access is not. Logging, review, appeal, delay, and purpose limits can provide safeguards when the original user can no longer contest a decision. A general threat model may not adequately capture these variations. Future work could develop scenario-specific threat models for different forms of post-user access, building on the cases documented here.

A distinct threat arises when the deceased's data is used to generate digital twins, ghostbots, or voice clones~\cite{cunneen2025bones,harbinja2023governing,vander2026maybe,yang2025digital}. The risk here is secondary use by a service provider or third party, not unauthorized survivor access. Because many data-protection regimes exclude the deceased, such reuse may not constitute a legal breach, even if it violates the original context of disclosure and the deceased can no longer object. Post-user governance should therefore treat generative reuse as a separate action requiring authorization, ideally specified by the user in advance.

\subsection{Toward a Broader Paradigm: Accounts as the Unit of Security}
\label{ssec:paradigm}
Our analysis invites us to reconsider the unit through which security and privacy are understood. Research in these areas often centers the user as the person who authenticates, consents, configures settings, and bears the consequences of a breach. Yet passwords, device locks, recovery flows, fraud controls, and retention policies continue to govern accounts and their associated data even when the user can no longer act. Hence, we propose considering post-user governance as part of the account lifecycle. The account remains the technical unit through which actions are managed, but its contents may involve different interests, including those of the deceased, survivors, and other people whose data remains stored there. Treating accounts as the unit of governance does not mean that each resource within them should be handled in the same way.

Similar questions may arise when employees leave organizations, users abandon accounts, or individuals become incapacitated. In each case, the account may persist even when the person who previously managed it is no longer available or able to make decisions about it. For example, an employee's departure may leave behind accounts containing organizational data, while incapacity may prevent someone from managing important personal or financial accounts. These situations raise questions about who should be allowed to act, what authority they should have, and how existing privacy and security protections should continue to apply. They suggest that security systems should consider changes in user participation alongside the familiar stages of account creation, use, and recovery. However, our empirical analysis focuses specifically on post-mortem cases, and these related conditions require further investigation before the framework can be extended to them.

\section{Ethical Considerations}
This study analyzes public Reddit posts, but the topic is sensitive because many posts involve death, grief, family conflict, fraud, and uncertainty about a deceased person's data. We therefore treated the corpus as sensitive user-generated content: we did not retain usernames in the analysis dataset, report only aggregate results, and do not publish raw posts, URLs, usernames, or post identifiers. When examples are used, we paraphrase rather than quote verbatim to reduce searchability and re-identification risk. We also avoid judging whether individual posters had legitimate authority to access a deceased person's data; instead, our analysis focuses on the structure of the reported problem, including the asset, actor, requested action, barrier, risk, and governance gap.

\section{Limitations}
\label{sec:limitations}
Our findings reflect how post-mortem digital problems are described in publicly available Reddit discussions. They do not capture cases that were resolved privately, never discussed online, or handled through legal and institutional channels. The corpus is also shaped by our subreddit selection and screening process. Technical support communities were particularly prominent in the final dataset, which may have contributed to the frequency of device access and data-loss problems. Similarly, reported policy gaps may reflect limited awareness of existing procedures rather than their absence. Hence, the findings should be interpreted as patterns within the selected discussions, not estimates of how frequently these problems occur in the wider population.

The framework also reflects the boundaries of this evidence. Cultural and religious practices, jurisdictional differences, prior wishes of the deceased, and disputes involving multiple claimants may affect decisions in ways that our data cannot fully capture. Finally, dominant-label coding simplifies cases involving several actors, resources, or risks, and the framework has not been independently evaluated as a decision-making tool.

\section{Conclusion}

Post-mortem digital governance faces a structural mismatch as digital systems continue enforcing access controls, recovery procedures, platform policies, fraud controls, and data-retention rules after the account holder can no longer participate. We analyzed $800$ Reddit posts, mapping post-mortem digital privacy problems across digital assets, claiming actors, requested actions, governance tensions, access barriers, policy gaps, emotional contexts, and risk types. Our findings show that these problems extend beyond social media memorialization and digital inheritance. Phones and devices often serve as gateways to digital remains, socially connected actors make most post-mortem claims, and data loss emerges as a significant privacy and security harm. We introduced \textit{post-user security} to describe this condition, where accounts persist after the user agency assumed by security mechanisms has ended. The challenge extends beyond whether survivors should receive access to how systems evaluate legitimate post-mortem actions without the account holder's consent, authentication, appeal, recovery, or contextual clarification. Our Post-Mortem Digital Governance Framework highlights the need for purpose-limited, asset-specific, actor-sensitive, and context-aware mechanisms. This reframes digital security after death around scoped authority over persistent digital remains, moving beyond binary access decisions.

\begin{acks}
We acknowledge the Data Agency and Security (DAS) Lab at George Mason University (GMU), and Google for partially supporting this work. The opinions expressed are solely those of the authors.
\end{acks}

\bibliographystyle{ACM-Reference-Format}
\bibliography{main}

\end{document}